\documentclass[conference]{IEEEtran}
\usepackage{amsmath,amssymb,booktabs,tikz,cite}
\newcommand{\jj}{\mathrm{j}}
\newcommand{\snr}{\mathrm{SNR}}
\newcommand{\dd}{\Delta\mathbf{d}}
\newcommand{\bs}{\boldsymbol{\beta}}

\usepackage[hidelinks]{hyperref}

\begin{document}

\title{\Large{STAR-FIM: Simultaneously Transmitting and Reflecting Flexible Intelligent Metasurfaces for Wireless Communications}}

\makeatletter
\newcommand{\linebreakand}{%
  \end{@IEEEauthorhalign}
  \hfill\mbox{}\par
  \mbox{}\hfill\begin{@IEEEauthorhalign}
}

\author{

\IEEEauthorblockN{1\textsuperscript{st} Masoud Rahimi}
\IEEEauthorblockA{\textit{dept. of Electrical Engineering} \\
\textit{Sharif University of Technology}\\
Tehran, Iran \\
masoud.rahimi@sharif.edu}
\and
\IEEEauthorblockN{2\textsuperscript{nd} Hamid Behroozi}
\IEEEauthorblockA{\textit{dept. of Electrical Engineering} \\
\textit{Sharif University of Technology}\\
Tehran, Iran \\
behroozi@sharif.edu}
\and
\IEEEauthorblockN{3\textsuperscript{rd} Sima Sobhi-Givi}
\IEEEauthorblockA{\textit{dept. of Electrical Engineering} \\
\textit{University of Mohaghegh Ardabili}\\
Ardabil, Iran \\
s.sobhi@uma.ac.ir}
\linebreakand
\IEEEauthorblockN{4\textsuperscript{th} Mahdi Nouri}
\IEEEauthorblockA{\textit{dept. of Electrical Engineering} \\
\textit{Sharif University of Technology}\\
Tehran, Iran \\
mahdi.nouri@sharif.edu}

}

\maketitle
\begin{abstract}
This paper quantifies the transmit-power savings from surface deformation in a two-user multicast downlink assisted by a simultaneously transmitting and reflecting flexible intelligent metasurface (STAR-FIM). A base station sends a common message to users on opposite sides of the surface. We minimize its transmit power subject to a signal-to-noise ratio constraint at each user by jointly selecting the normal displacements, energy-splitting ratios, and phase shifts of the elements. For a fixed transmit beam and independent phase control, we derive the globally optimal energy split for any given geometry via scalar bisection. We then develop a cyclic search over discrete displacements and bound the remaining improvement on the search grid. With 30 elements, one transmit antenna, and a maximum displacement of half a wavelength, the proposed design reduces the required power by 2.56~dB on average relative to an optimized planar simultaneously transmitting and reflecting reconfigurable intelligent surface (STAR-RIS) and by 5.91~dB relative to two equal planar subarrays dedicated to transmission and reflection, respectively. The gain over STAR-RIS falls to 0.53~dB as the Rician factor on both surface links increases from 3 to 20~dB.
\end{abstract}

\section{Introduction}
A reconfigurable intelligent surface (RIS) can redirect incident waves to improve the effective channel between a base station (BS) and its users \cite{putrantoRIS}. Joint BS beamforming and surface phase control can reduce the power required to meet user quality-of-service constraints \cite{wuRIS}. For users on opposite sides of a surface, one way to provide full-space coverage is to divide a fixed aperture into adjacent transmitting and reflecting panels \cite{muSTAR}. We denote this benchmark by D-RIS and assign half of the elements to each panel throughout.

Simultaneously transmitting and reflecting RISs (STAR-RISs) extend coverage to both half-spaces \cite{ahmedSTAR,xuSTAR, R1}. Mu \emph{et al.} studied power minimization under energy splitting (ES), mode switching, and time switching for unicast and multicast \cite{muSTAR}. Under ES, each element divides its incident power between the two sides. The choice of phase model matters because some passive implementations couple the transmission and reflection phases \cite{liuCoupled,wangCoupled}. We adopt independent phases to isolate the contribution of geometry under ideal phase control.

Flexible intelligent metasurfaces (FIMs) introduce a further design variable through surface deformation. Prior work has examined shape control in multiple-input multiple-output links \cite{anMIMO}, jointly adjustable element positions and phase shifts in surface-assisted communications \cite{yangFIM}, and shape-dependent sensing performance \cite{tengFIM}. Hu \emph{et al.} optimized the geometry and phase shifts of a transmissive FIM in multipath channels \cite{huFIM}. Joint beamforming and shape design has also been studied for integrated sensing and communications \cite{wangISAC, R2}.

Two-sided surfaces with adjustable element positions are particularly relevant here. Zhao \emph{et al.} optimized movable-element STARS for weighted sum rate \cite{zhaoME}. Ghadi \emph{et al.} studied ES multicast using fluid integrated reflecting and emitting surfaces (FIRES), where each radiating position can vary within a designated subarea \cite{ghadiFIRES}. Movable elements have also been considered for sensing and covert communication \cite{zhouISCC}.

We investigate a different geometric constraint. Each element retains its in-plane coordinates and moves only along the panel normal. With one plane wave per hop, independent phase shifts can compensate for the phase changes induced by this motion. In multipath propagation, the same motion can change the magnitude of the field at an element. This distinction motivates a comparison with a planar STAR-RIS whose phases and ES ratios are already optimized.

We derive the exact fixed-geometry split for a two-user multicast link with direct paths, develop a joint displacement and splitting update, and bound the potential improvement remaining on a finite grid. Paired channel realizations isolate the gains from optimizing the energy split and from subsequently deforming the surface.

\section{System Model}
\subsection{Network and Surface Geometry}
As shown in Fig.~\ref{sys}, a base station (BS) with $N$ antennas transmits a common symbol $s$, with $\mathbb E|s|^2=1$, to two single-antenna users in the same time--frequency resource. The BS and user $r$ occupy the reflection half-space. User $t$ occupies the transmission half-space. Both users receive a direct non-line-of-sight (NLoS) component. A passive simultaneously transmitting and reflecting flexible intelligent metasurface (STAR-FIM) additionally redirects the incident field toward both users.

\begin{figure}[!t]
\centering
\includegraphics[width=\columnwidth]{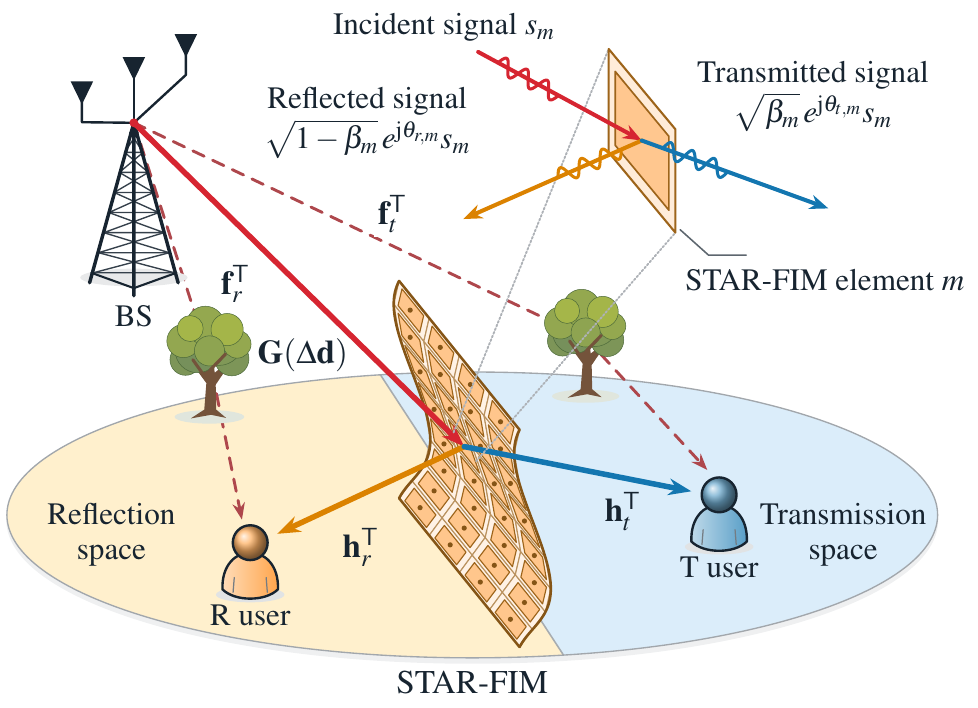}
\caption{Two-user STAR-FIM multicast. Solid arrows indicate the Rician surface links and dashed arrows the direct Rayleigh links. Element $m$ splits its incident signal $s_m=\sqrt P[\mathbf G(\dd)\mathbf w]_m s$ between the two sides. The same links apply to both planar benchmarks.}
\label{sys}
\end{figure}

Following the normal-displacement model of flexible intelligent metasurfaces (FIMs) \cite{tengFIM,yangFIM}, we describe surface morphing by $\dd=[\Delta d_1,\ldots,\Delta d_M]^{\mathsf T}$. The $M=M_x M_z$ elements occupy a rectangular grid with half-wavelength pitch in the reference $x$--$z$ plane. Relative to the panel center, element $m$ has position
\begin{equation}
 \mathbf p_m=[x_m,\Delta d_m,z_m]^{\mathsf T},\quad
 |\Delta d_m|\le d_{\max},
\end{equation}
where $x_m,z_m$ are fixed coordinates in meters, $\Delta d_m$ is the signed displacement along $y$, and $d_{\max}$ is the maximum morphing range. The normalized bound is $D=d_{\max}/\lambda$, where $\lambda$ is the wavelength. The surface remains fixed over each codeword. Independent displacements idealize the mechanical degrees of freedom. We neglect elastic and electromagnetic coupling, shadowing between elements, and changes in element orientation.

\subsection{Channel Model}
We assume quasi-static narrowband propagation and perfect channel state information. The BS employs a uniform linear array along $x$, centered at the origin. Its antenna offsets are $\mathbf b_n=[(n-(N+1)/2)\lambda/2,0,0]^{\mathsf T}$. Let $\mathbf G(\dd)\in\mathbb C^{M\times N}$ denote the BS-to-surface channel, $\mathbf h_k^{\mathsf T}(\dd)\in\mathbb C^{1\times M}$ the surface-to-user channel, and $\mathbf f_k^{\mathsf T}\in\mathbb C^{1\times N}$ the direct BS-to-user channel, $k\in\mathcal K=\{t,r\}$. We store forward propagation coefficients, hence the ordinary transpose.

\subsubsection{Surface-assisted links}
For each link $j\in\{g,t,r\}$, let $\ell_j=\rho_0(r_j/r_0)^{-\alpha_s}$ be its large-scale power gain, where $r_g$ is the BS-to-panel distance and $r_k$ the panel-to-user distance. We use a geometric Rician model with one line-of-sight (LoS) ray and $L$ diffuse rays. Define $\kappa=2\pi/\lambda$ and
\begin{equation}
 \xi_{j,0}=\sqrt{\frac{K}{K+1}},\quad
 \xi_{j,l}=\frac{w_{j,l}}{\sqrt{K+1}},\quad
 w_{j,l}\sim\mathcal{CN}(0,1/L)
\end{equation}
for $l=1,\ldots,L$, where $K$ is the linear Rician factor and $K_{\rm dB}=10\log_{10}K$. The diffuse weights are independent across paths and links. The unit vector $\mathbf u_{j,l}$ points along propagation, with $l=0$ denoting the center-to-center LoS direction. Under a plane-wave model,
\begin{align}
 G_{mn}&=\sqrt{\ell_g}\sum_{l=0}^L \xi_{g,l}
 e^{-\jj\kappa\mathbf u_{g,l}^{\mathsf T}(\mathbf p_m-\mathbf b_n)},\\
 h_{k,m}&=\sqrt{\ell_k}\sum_{l=0}^L \xi_{k,l}
 e^{\jj\kappa\mathbf u_{k,l}^{\mathsf T}\mathbf p_m}.
\end{align}
For the BS--panel link we approximate each ray by a common propagation direction over both arrays. The opposite signs arise because the panel is the receiving endpoint on the first hop and the radiating endpoint on the second. Within a realization, path weights and angles are fixed across all displacements. Morphing can therefore change the magnitudes through multipath interference. Although each hop is Rician, the cascaded channel is not assumed to be Rician.

\subsubsection{Direct links}
Let $R_k$ denote the actual distance from the BS center to user $k$. With no direct LoS component, we use
\begin{equation}
 \mathbf f_k=\sqrt{\rho_0(R_k/r_0)^{-\alpha_d}}\,\mathbf z_k,
 \quad \mathbf z_k\sim\mathcal{CN}(\mathbf0,\mathbf I_N).
\end{equation}
The direct channels are independent of each other and of the surface-path fading, conditional on user locations. These Rayleigh links are identical across the three designs and independent of surface displacement \cite{R3}.

\subsection{Surface Coefficients and Received Signal}
The BS sends $\mathbf x=\sqrt P\,\mathbf w s$ with total power $P$. We fix $\mathbf w=\mathbf1_N/\sqrt N$, a unit-norm broadside beam toward the panel. This choice isolates surface design from transmit beam optimization. The case $N=1$ gives the single-antenna reference.

For side $k$, define $\boldsymbol\Theta_k=\operatorname{diag}(q_{k,1},\ldots,q_{k,M})$. Under the energy-splitting (ES) protocol \cite{muSTAR},
\begin{equation}
 q_{t,m}=\sqrt{\beta_m}e^{\jj\theta_{t,m}},\quad
 q_{r,m}=\sqrt{1-\beta_m}e^{\jj\theta_{r,m}}.
\end{equation}
We define $\beta_{t,m}=\beta_m$ and $\beta_{r,m}=1-\beta_m$. Here $\beta_m\in[0,1]$ is the transmitted fraction of the power incident on element $m$. Thus $|q_{t,m}|^2+|q_{r,m}|^2=1$. Independent continuous phases are an idealized assumption. The three designs use the same projected aperture and number of elements. 
\begin{itemize}
\item \emph{D-RIS:} We adopt the panel layout of \href{https://ieeexplore.ieee.org/document/9570143}{Baseline Scheme~1} in \cite{muSTAR}. Two adjacent planar panels ($\dd=\mathbf0$) dedicate $M/2$ elements each to transmission and reflection, respectively. We optimize only their phases and retain both direct links.
\item \emph{STAR-RIS:} A planar simultaneously transmitting and reflecting RIS has $\dd=\mathbf0$ and optimizes the ES ratios and both phase profiles.
\item \emph{STAR-FIM:} The same ES design is augmented by the displacement vector $\dd$.
\end{itemize}
For $n_k\sim\mathcal{CN}(0,\sigma^2)$, the received signal is
\begin{equation}
 y_k=\sqrt P\left(\mathbf f_k^{\mathsf T}+
 \mathbf h_k^{\mathsf T}(\dd)\boldsymbol\Theta_k\mathbf G(\dd)\right)
 \mathbf w s+n_k .
 \label{rx}
\end{equation}
For all three designs, each user receives a direct contribution and a surface-assisted contribution. Both carry the same symbol. For D-RIS, the latter contribution comes from the dedicated half of the aperture.

Define $v_k=\mathbf f_k^{\mathsf T}\mathbf w$ and $c_{k,m}=h_{k,m}[\mathbf G\mathbf w]_m$. The received signal-to-noise ratio (SNR) is
\begin{equation}
 \snr_k=\frac P{\sigma^2}\left|v_k+\sum_{m=1}^M c_{k,m}q_{k,m}\right|^2.
\end{equation}
\section{Problem Formulation}
Let $\bs$ and $\boldsymbol\theta$ collect the splitting ratios and phase shifts. For a common SNR target $\gamma$, the STAR-FIM design problem is
\begin{equation}
\begin{aligned}
 \underset{P,\dd,\bs,\boldsymbol\theta}{\operatorname{minimize}}\quad & P\\
 \operatorname{subject~to}\quad &\snr_k\ge\gamma,\quad k\in\mathcal K,\\
 &0\le\beta_m\le1,\quad |\Delta d_m|\le d_{\max},\quad \forall m,\\
 &0\le\theta_{k,m}<2\pi,\quad \forall k,m,\quad P\ge0 .
\end{aligned}\label{p}
\end{equation}
Setting $\dd=\mathbf 0$ gives the STAR-RIS problem. Fixing the equal partition as well gives D-RIS. The objective excludes control and actuation power. The dependence of the cascaded coefficients on the element positions makes \eqref{p} nonconvex.

\section{Proposed Solution}
\subsection{Phase Alignment and Power Elimination}
For fixed $\dd$ and $\bs$, the triangle inequality bounds each effective channel magnitude by $|v_k|+\sum_m |c_{k,m}|\sqrt{\beta_{k,m}}$. Independent phases attain both bounds simultaneously with
\begin{equation}
 \label{phaseopt}\theta_{k,m}^{\star}=\arg(v_k)-\arg(c_{k,m})\pmod{2\pi}.
\end{equation}
For $v_k=0$, take the reference phase to be zero. Let $a_m=|c_{t,m}|$, $b_m=|c_{r,m}|$, and $\delta_k=|v_k|$. The coherent amplitudes on the two sides are
\begin{equation}
 T=\delta_t+\sum_m a_m\sqrt{\beta_m},\qquad
 R=\delta_r+\sum_m b_m\sqrt{1-\beta_m}.
\end{equation}
Eliminating $P$ from \eqref{p} gives the equivalent problem
\begin{equation}
 A^\star=\max_{\substack{|\Delta d_m|\le d_{\max}\\0\le\beta_m\le1}}\min\{T,R\},
 \qquad P^\star=\frac{\gamma\sigma^2}{(A^\star)^2}.
 \label{reduced}
\end{equation}
For D-RIS, set $\mathcal M_t=\{1,\ldots,M/2\}$ and $\mathcal M_r=\{M/2+1,\ldots,M\}$ in row-major order. With $\beta_m=1$ on $\mathcal M_t$ and $\beta_m=0$ on $\mathcal M_r$, the optimal phase-aligned amplitudes are
\begin{equation}
 T_D=\delta_t+\sum_{m\in\mathcal M_t} a_m,\qquad
 R_D=\delta_r+\sum_{m\in\mathcal M_r} b_m.
\end{equation}
The required power is $\gamma\sigma^2/\min\{T_D,R_D\}^2$. The two halves have equal element counts but can intercept different amounts of power.
\subsection{Optimal Energy Splitting for Fixed Geometry}
For any $\mu\in[0,1]$, the smaller amplitude is bounded above by $\mu T+(1-\mu)R$. Applying the Cauchy--Schwarz inequality separately to each element yields
\begin{align}
 \min\{T,R\}&\le\mu T+(1-\mu)R\le F(\mu),\\
 F(\mu)&=\mu\delta_t+(1-\mu)\delta_r+\sum_m \psi_m(\mu),\\
 \psi_m(\mu)&=\sqrt{\mu^2a_m^2+(1-\mu)^2b_m^2}.
\end{align}
The second inequality holds with equality for
\begin{equation}
 \beta_m(\mu)=\frac{\mu^2a_m^2}{\psi_m^2(\mu)} .
 \label{split}
\end{equation}
For positive magnitudes, $T-R$ is continuous and strictly increasing in $\mu$. If $\delta_t\ge\delta_r+\sum_m b_m$, the choice $\mu=0$ allocates all surface power to reflection and attains $F(0)$. If $\delta_r\ge\delta_t+\sum_m a_m$, $\mu=1$ is optimal and all surface power is transmitted. Otherwise, bisection identifies the unique $\mu^\star\in(0,1)$ for which $T=R$. Both bounds are then tight, proving global optimality for the given geometry.

\subsection{Joint Displacement and Splitting Update}
We discretize $[-d_{\max},d_{\max}]$ into an odd number $J$ of uniformly spaced candidates, including zero. We initialize the array at $\dd=\mathbf 0$ and solve \eqref{split}. When updating element $m$, let $U$ and $V$ denote the coherent amplitudes including the direct paths but excluding that element. For each candidate displacement, let $a$ and $b$ be its two cascaded magnitudes. Setting $\beta_m=\cos^2\phi$ gives the scalar problem
\begin{equation}
 \max_{0\le\phi\le\pi/2}
 \min\{U+a\cos\phi,V+b\sin\phi\}.
\end{equation}
The first argument decreases with $\phi$ and the second increases. The optimum occurs at their intersection if it lies in the interval, or at the appropriate endpoint otherwise. With $[x]_l^u=\min\{u,\max\{l,x\}\}$, the solution is
\begin{equation}
 \phi^\star=\left[\arccos\!\left[\frac{V-U}{\sqrt{a^2+b^2}}\right]_{-1}^{1}
 -\arctan(b/a)\right]_{0}^{\pi/2}.
\end{equation}
We accept the best candidate if its relative improvement exceeds $10^{-12}$. After each sweep, we optimize all splits and stop at the sweep limit or when the relative improvement falls below the tolerance for all draws. Algorithm~1 summarizes the procedure for one channel realization.

The minimum amplitude is nondecreasing. Hence, the required power cannot exceed the STAR-RIS baseline, but global optimality is not guaranteed. Computing the BS array factors and caching the channels costs $O(NL+MJL)$. With cached sums and $B$ bisections, each sweep costs $O(M(J+B))$.

\begin{table}[!t]
\small
\hrule\smallskip
\textbf{Algorithm 1}~~Joint ES and surface morphing for STAR-FIM
\smallskip\hrule\smallskip
\textbf{Input:} Channel paths, $\mathbf f_t,\mathbf f_r$, fixed $\mathbf w$, grid $\mathcal D$, and SNR target $\gamma$.\\
\textbf{1:} Set $\dd=\mathbf 0$. Cache the two cascaded magnitudes for each element and grid position.\\
\textbf{2:} Compute the optimal STAR-RIS split using \eqref{split} and the endpoint tests. Store $T$ and $R$.\\
\textbf{3:} \textbf{Repeat} for each sweep:\\
\textbf{4:} \quad \textbf{For} $m=1,\ldots,M$ \textbf{do}\\
\textbf{5:} \qquad Remove the current contributions of element $m$.\\
\textbf{6:} \qquad Evaluate the optimal split angle at each grid point.\\
\textbf{7:} \qquad Retain the best improving pair $(\Delta d_m,\beta_m)$ and update the two sums. Keep the old pair on ties.\\
\textbf{8:} \quad \textbf{End for}\\
\textbf{9:} \quad Reoptimize all ES ratios for the current geometry.\\
\textbf{10:} \textbf{Until} the stopping criterion is met.\\
\textbf{Output:} $\dd$, $\bs$, aligned phases, and $P=\gamma\sigma^2/\min(T,R)^2$.
\smallskip\hrule
\end{table}
\begin{figure*}[!t]
\centering
\includegraphics[width=.98\textwidth]{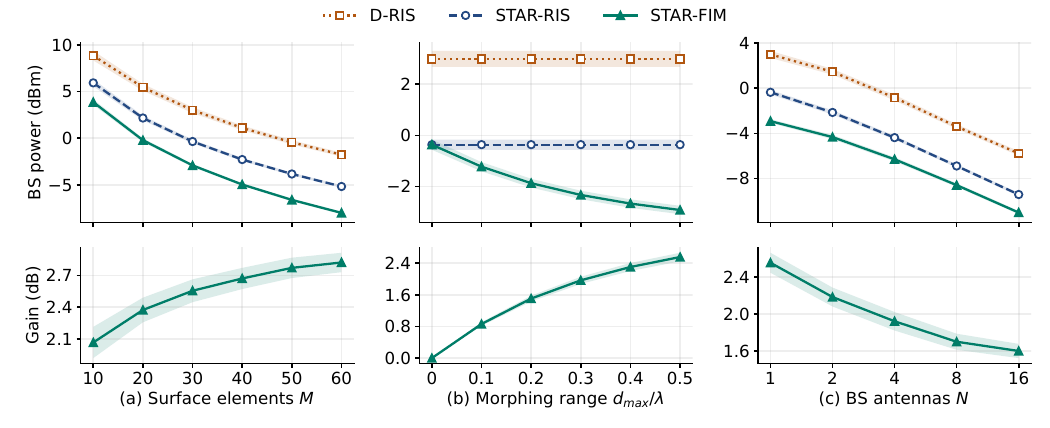}
\caption{Mean BS transmit power (top) and paired STAR-FIM gain over STAR-RIS (bottom) versus surface size, normalized morphing range, and BS antenna count. Shading denotes pointwise 95\% confidence intervals.}
\label{geometry}
\end{figure*}
\subsection{Finite-Grid Performance Bound}
For any $\mu\in[0,1]$, maximizing each summand in $F(\mu)$ over the displacement grid $\mathcal D$ yields
\begin{equation}
 U(\mu)=\mu\delta_t+(1-\mu)\delta_r+
 \sum_m\max_{\Delta d_m\in\mathcal D}\psi_m(\mu).
\end{equation}
This bounds the optimal minimum amplitude on the grid from above. For an achieved amplitude $\widehat A$, the remaining possible power improvement is at most $20\log_{10}(U(\mu)/\widehat A)$ dB. We evaluate this bound at the final fixed-geometry dual weight. It applies to the prescribed beam and discrete grid only.

\section{System Parameters}
The BS and panel center are at $(0,0,0)$ and $(0,50,0)$ m. Users are independently uniform on opposite horizontal semicircles of radius 3 m about the panel center. User $t$ lies on the positive local $y$ side. Diffuse directions are uniform on the positive $y$ hemisphere for $g,t$ and the negative hemisphere for $r$.
\begin{table}[!t]
\caption{System and Optimization Parameters}
\label{params}
\centering\small
\begin{tabular}{@{}ll@{}}
\toprule
Parameter & Value\\\midrule
Array dimensions $M_x\times M_z$ & $5\times(M/5)$\\
Element spacing & $\lambda/2$\\
BS antennas $N$ & 1 (1, 2, 4, 8, 16)\\
Elements $M$ & 30 (10 to 60 in steps of 10)\\
Normalized travel bound $D$ & 0.5 (0 to 0.5 in steps of 0.1)\\
Rician factor $K_{\rm dB}$ & 3 dB ($-10$ to 20 by 5 dB)\\
Diffuse paths per link $L$ & 5 (1, 2, 3, 5, 10, 15, 20)\\
Reference gain at 1 m & $-30$ dB\\
Surface exponent $\alpha_s$ & 2.2\\
Direct exponent $\alpha_d$ & 3.5 (2.5 to 4.5 by 0.5)\\
Noise power $\sigma^2$ & $-90$ dBm\\
Common SNR target & 10 dB\\
Grid size $J$ / bisections $B$ & 21 / 46\\
Maximum sweeps & 8\\
Relative stopping tolerance & $10^{-9}$\\
Channel realizations / seed & 100 / 2026\\
\bottomrule
\end{tabular}
\end{table}
Table~\ref{params} lists nominal values and one-at-a-time sweeps. The direct exponent is a modeling assumption. Each draw uses the same users, paths, and projected aperture for all methods. The BS uses a common fixed beam, without precoder optimization. Increasing $N$ uses nested direct-channel vectors, and varying $L$ preserves total diffuse variance.

We evaluate per-draw power in dBm and quantify the contribution of geometry by $10\log_{10}(P_{\rm STAR\text{-}RIS}/P_{\rm STAR\text{-}FIM})$. The corresponding percentage saving is computed in linear power before averaging. The mean in dBm corresponds to the geometric mean in watts.

\begin{figure*}[!t]
\centering
\includegraphics[width=.98\textwidth]{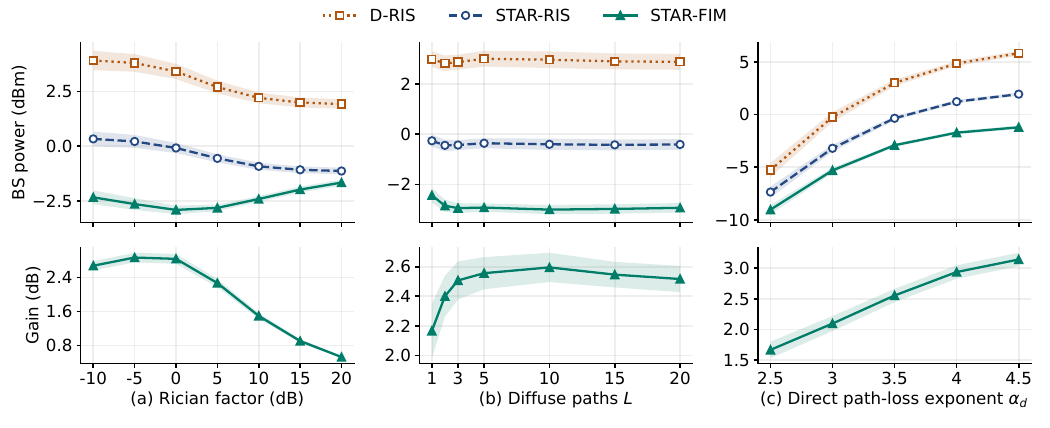}
\caption{Effect of surface-hop fading, diffuse path count, and direct-link attenuation on mean BS power (top) and paired STAR-FIM gain over STAR-RIS (bottom). Each panel varies one parameter at a time.}
\label{channel}
\end{figure*}
We verify both SNRs and energy conservation using \eqref{rx}. STAR-RIS admits the fixed D-RIS partition, and STAR-FIM starts from the optimized STAR-RIS. Hence, for each draw,
\begin{equation}
 P_{\rm STAR\text{-}FIM}\le P_{\rm STAR\text{-}RIS}\le P_{\rm D\text{-}RIS}.
\end{equation}
The STAR designs coincide at $D=0$.

\section{Numerical Results}
\subsection{Power Savings at the Reference Operating Point}
Shading gives approximate pointwise 95\% confidence intervals (mean $\pm1.96$ standard errors) over 100 realizations, with paired differences for gains.

At the nominal setting, D-RIS assigns 15 elements to each side. Its mean required power is 2.99 dBm. User $t$ sets the power in 59 draws and user $r$ in 41. Optimizing the ES ratios over the same planar aperture lowers the mean to $-0.36$ dBm for STAR-RIS, a gain of 3.36 dB. STAR-FIM requires $-2.92$ dBm, yielding a total gain of 5.91 dB over D-RIS.

The gain over STAR-RIS is 2.56 dB (95\% interval, 2.45--2.66 dB). Averaging the fractional savings in linear power gives 44.1\%.

\subsection{Aperture, Morphing Range, and BS Array Size}
Fig.~\ref{geometry}(a) shows that the mean gain over STAR-RIS increases from 2.07 to 2.82 dB as $M$ increases from 10 to 60. The element pitch is fixed, so the aperture also increases. As each D-RIS subarray grows from five to 30 elements, the mean power required to meet the SNR target falls from 7.49 to $-2.37$ dBm for user $t$ and from 6.49 to $-2.63$ dBm for user $r$. Multicast requires the larger of the two powers in each realization. Its mean falls from 8.83 to $-1.77$ dBm. The fixed partition prevents either side from drawing on the other half of the aperture when the two channels differ in strength.

In Fig.~\ref{geometry}(b), the two STAR designs coincide at $D=0$, as required by the model. The first $0.1\lambda$ of available displacement yields 0.86 dB, whereas increasing the bound from $0.4\lambda$ to $0.5\lambda$ adds 0.25 dB. Both planar benchmarks are independent of $D$. Keeping $J$ fixed changes the grid spacing, so consecutive grids need not be nested.

Increasing $N$ from 1 to 16 lowers the mean STAR-FIM power from $-2.92$ to $-11.02$ dBm, while the additional gain over STAR-RIS decreases to 1.60 dB in Fig.~\ref{geometry}(c). Broadside beamforming scales the incident LoS amplitude by $\sqrt N$, favoring a component whose magnitude is insensitive to displacement. D-RIS power falls from 2.99 to $-5.78$ dBm. The projected direct links retain the same marginal distribution for all $N$.

\begin{figure}[!t]
\centering
\includegraphics[width=\columnwidth]{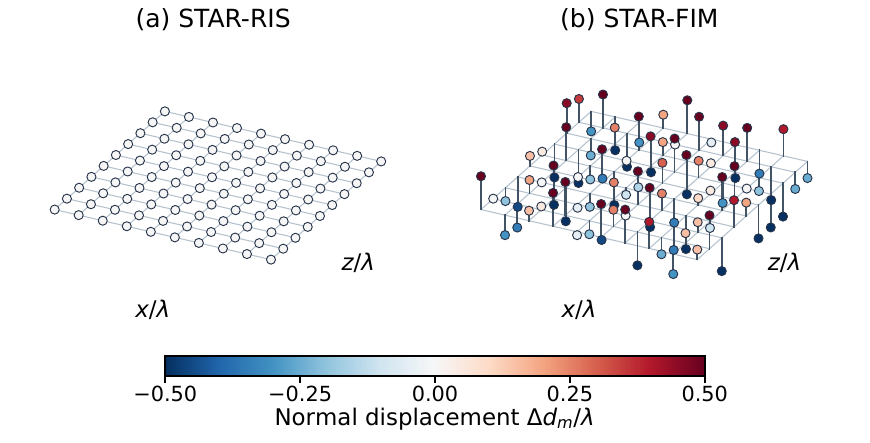}
\caption{Element positions for a $10\times10$ array on the same channel draw. Stems show signed displacement from the reference plane. Color encodes $\Delta d_m/\lambda$.}
\label{shape}
\end{figure}
\subsection{Propagation Conditions}
The mean STAR-FIM gain over STAR-RIS in Fig.~\ref{channel}(a) is largest among the sampled points at $K_{\rm dB}=-5$ (2.87 dB) and falls to 0.53 dB at 20 dB. Over the same sweep from $-5$ to 20 dB, D-RIS power falls from 3.81 to 1.93 dBm, whereas STAR-FIM power rises from $-2.65$ to $-1.67$ dBm. As the specular component dominates the diffuse field, the amplitude changes accessible through displacement diminish. In the pure LoS limit of both surface hops, the phase alignment in \eqref{phaseopt} compensates for displacement even in the presence of the direct links.

At fixed aggregate diffuse power, increasing $L$ from one to five raises the mean gain from 2.17 to 2.56 dB. The means for $L=5,10,15,20$ lie between 2.52 and 2.60 dB [Fig.~\ref{channel}(b)]. These small differences do not establish a preferred path count. Fig.~\ref{channel}(c) shows a stronger sensitivity to the direct links. As $\alpha_d$ increases from 2.5 to 4.5, the gain rises from 1.67 to 3.14 dB. Weaker direct paths increase reliance on both surface hops. Over this range, the gain over D-RIS grows from 3.76 to 7.02 dB.

\begin{figure}[!t]
\centering
\includegraphics[width=\columnwidth]{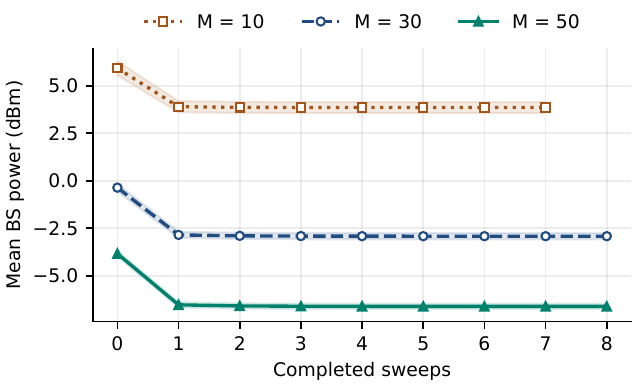}
\caption{Mean BS transmit power over 100 channel realizations versus completed sweeps. Sweep zero is the optimized STAR-RIS for each $M$. Subsequent sweeps update STAR-FIM. Shading indicates pointwise 95\% confidence intervals.}
\label{prog}
\end{figure}
\subsection{Optimized Surface Geometry}
Fig.~\ref{shape} illustrates a separate $10\times10$ array at $D=0.5$ on the first realization. Of the 100 elements, 45 move in the negative normal direction, 48 in the positive direction, and seven remain in the plane. The 38 elements at the travel limits illustrate the potential impact of mechanical constraints. For this single realization, STAR-RIS requires $-9.32$ dBm and STAR-FIM requires $-12.46$ dBm.

\subsection{Convergence and Search Accuracy}
In Fig.~\ref{prog}, the first STAR-FIM sweep saves 2.02, 2.49, and 2.69 dB for $M=10,30,50$, respectively, exceeding 97\% of each final gain. After two sweeps, all three means are within 0.024 dB of their final values. The smallest array stops after seven sweeps and the others run for eight. D-RIS requires no iterative search.

For $M=30$, the finite-grid bound in Section~IV-D on the remaining improvement averages 0.035 dB and reaches at most 0.243 dB across the 100 draws. This certificate applies to the 21-point grid with a fixed BS beam.

\section{Conclusion}
In two-user multicast, STAR-FIM reduced mean BS transmit power by 5.91 dB relative to the fixed D-RIS partition at the nominal setting. Of this gain, 2.56 dB came from deformation beyond optimized planar energy splitting. Deformation was most beneficial with weak direct links and appreciable multipath. Practical gains depend on phase coupling, mechanical constraints, and actuation costs.

\bibliographystyle{IEEEtran}
\bibliography{references}
\end{document}